\ifdefined\pdfminorversion\pdfminorversion=7\fi
\documentclass[10pt,journal,compsoc]{IEEEtran}
\usepackage[T1]{fontenc}
\usepackage[utf8]{inputenc}
\usepackage{amsmath,amssymb,amsfonts,amsthm,mathtools}
\usepackage{graphicx,xcolor,textcomp,booktabs,array,multirow,threeparttable}
\usepackage[caption=false,font=footnotesize,labelfont=sf,textfont=sf]{subfig}
\usepackage[ruled,linesnumbered]{algorithm2e}
\usepackage[nocompress]{cite}
\usepackage{url}
\usepackage{placeins}
\usepackage{float}
\graphicspath{{../pic/TMC/}}

\newcommand{\vect}[1]{\boldsymbol{#1}}
\newcommand{\pos}[1]{\left[#1\right]_{+}}

\makeatletter
\providecommand{\subparagraph}{%
  \@startsection{subparagraph}{5}{\parindent}{3.25ex plus 1ex minus .2ex}%
  {-1em}{\normalfont\normalsize\bfseries}%
}
\makeatother
\usepackage{titlesec}

\titleformat{\subsubsection}[runin]{\normalfont\normalsize\itshape}{\arabic{subsubsection})}{0.5em}{}[.]
\titlespacing{\subsubsection}{0pt}{0.2ex plus 0.1ex minus 0.1ex}{0.1ex plus 0.1ex}
\AtBeginDocument{%
  \setlength{\abovedisplayskip}{2pt plus 1pt minus 1pt}%
  \setlength{\belowdisplayskip}{2pt plus 1pt minus 1pt}%
  \setlength{\abovedisplayshortskip}{1pt plus 0.5pt minus 0.5pt}%
  \setlength{\belowdisplayshortskip}{1pt plus 0.5pt minus 0.5pt}%
  \setlength{\itemsep}{0pt plus 0ex}%
}

\begin{document}
\bstctlcite{IEEEreference:BSTcontrol}
\title{Dual-Timescale Constrained Reinforcement Learning for Reliable Multi-UAV Communications}
\author{Haoran Peng, William Weijia Zheng, Hang Liu, and Ying-Jun Angela Zhang%
\thanks{Haoran Peng, William Weijia Zheng, and Ying-Jun Angela Zhang are with
 the Department of Information Engineering, The Chinese University of Hong Kong,
 Hong Kong S.A.R. (e-mail: \{hrpeng, zw023, yjzhang\}@ie.cuhk.edu.hk).}%
\thanks{Hang Liu is with the State Key Laboratory of Internet of Things for Smart City and Department of Electronic and Communication Engineering, University of Macau,
 Macao S.A.R. (e-mail: hangliu@um.edu.mo).}}
\markboth{IEEE Transactions on Mobile Computing}%
{Peng, Zheng, Liu, and Zhang: Reliable Multi-UAV Communications}
\IEEEtitleabstractindextext{%
\begin{abstract}
Shared-spectrum unmanned aerial vehicle (UAV) swarms must sustain payload uplinks while delivering safety broadcasts to every designated receiver under separation and battery requirements. Subchannel, power, and discrete movement decisions jointly determine service reliability, yet radio and mobility control operate at different periods.
Independently selected actions can jointly cause missed broadcasts that impair collision avoidance or remote identification, as well as separation violations that increase the risk of midair collisions.
This paper develops a dual-timescale quadratic-penalty multi-agent deep Q-network (DT-QP-MADQN) framework that learns reliable distributed action proposals with joint execution protection. Slotwise radio returns and discounted movement-interval returns assign throughput and constraint feedback to the corresponding control decisions. Quadratic costs preserve feedback from pre-repair reception losses and movement conflicts even when execution shields correct those actions. At execution, the physical shield screens movements and the communication shield searches for a repair when a proposal misses a reception target. In the experiments, quadratic feedback improves broadcast reception with communication repair disabled. With both shields, all required broadcasts are delivered and no separation violations are observed under the stated tolerance. With both shields and the slower mobility cadence, quadratic feedback reduces the mean repair rate from 100\% to 0\% in continuous tests and to 6.18\% under independent resets. In continuous tests, mean communication-shield processing time falls by 62\%, from 1.950 to 0.743 ms per slot.
\end{abstract}
}
\maketitle
\IEEEdisplaynontitleabstractindextext

\section{Introduction}
\label{Sec: Intro}
\begin{figure}[!t]
\centering
\includegraphics[width=0.87\columnwidth]{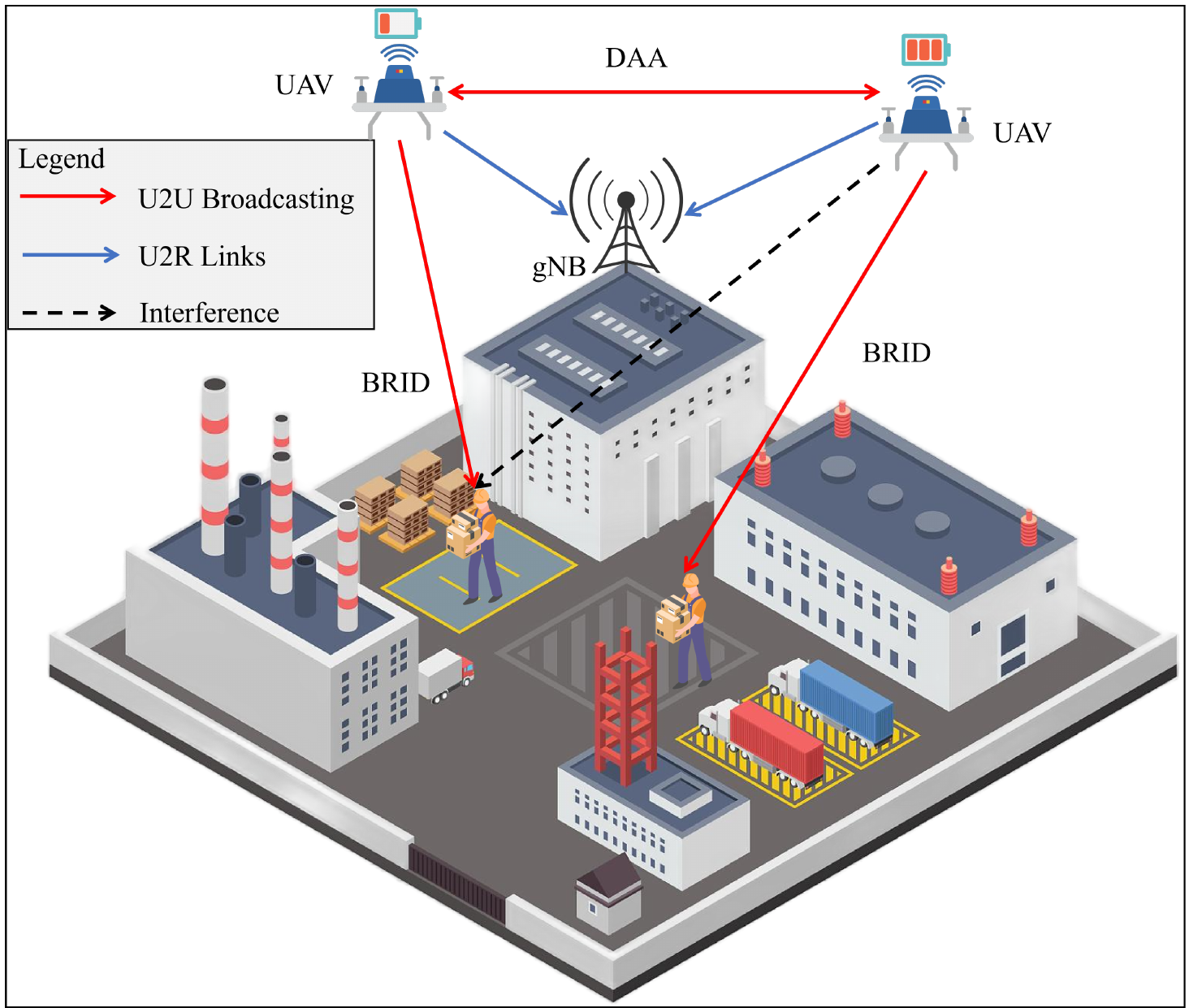}
\caption{UAV communication services: DAA broadcasts to other UAVs,
BRID broadcasts to assigned ground receivers, and payload uplinks to
the gNB. Position information supports mobility decisions and physical
shielding.}
\label{fig:system}
\end{figure}

Unmanned aerial vehicle (UAV) swarms depend on wireless links for transmitting both application data and the information needed for safe coordination \cite{11411707}. 
As illustrated in Fig.~\ref{fig:system}, each UAV sends payload data to a ground base station (gNB), while broadcasting detect-and-avoid (DAA) information to other UAVs and broadcast remote identification (BRID) information to ground receivers.
These services share limited spectrum but have different delivery objectives: payload utility accumulates across uplinks, whereas each safety broadcast must reach every designated receiver within one radio slot.
The UAVs must also maintain minimum mutual distances and sufficient battery reserves.
Optimization of subchannel, transmit-power, and discrete-mobility decisions therefore needs to sustain payload throughput while satisfying coupled broadcast and physical operating requirements.

Multi-agent reinforcement learning (RL) provides adaptive policies for
joint UAV resource and mobility control \cite{10934003,10713326}.
In the considered network, each UAV uses shared channel state information
(CSI), yet separately selected actions must meet joint requirements.
The central difficulty is that improving one UAV's payload rate can create enough interference to prevent a required receiver from decoding another UAV's safety broadcast. 
Movement further couples communication and safety by changing both link quality and inter-UAV distances.
Learning must account for these effects over different decision periods, one slot for a radio action and the interval until the next movement decision for a mobility action. 
Throughput alone does not measure missed receptions or proposed separation violations, so the learners need explicit feedback on both deficits.
The learners use these deficits to penalize the proposed actions. 
With a quadratic penalty, the same increase in deficit adds more cost when the deficit is already large, giving the learners a stronger incentive to avoid severe violations. 
A learned policy can still propose a joint action that misses a reception or separation target in a given slot.
Execution shields handle these cases, while frequent joint radio repair adds online computation.

Multi-agent methods coordinate UAV trajectories and radio resources across agents to improve link robustness and cooperative transmission \cite{11370447,11173840}. Dual-timescale designs paired slower deployment or positioning decisions with faster radio allocation \cite{10778659,11455597}. Constraint-aware learning incorporated service requirements into wireless decisions \cite{11075965}, including quadratic costs for quality-of-service (QoS) power control \cite{Tsourdinis2026RAN}.
At execution, action correction protected timely transmissions by revising proposed allocations \cite{11087615}.
In the UAV swarm, a communication shield can similarly restore all required receptions by repairing a joint radio proposal. 
A broadcast penalty computed only after a successful repair would be zero, even though the original proposal missed receptions and triggered a joint search. 
The challenge is to train each UAV's radio and mobility policies at their respective decision periods using feedback on the original proposals, so their independently selected actions are more likely to meet the joint reception and separation requirements.
A radio proposal that already meets every reception target can pass the shield's check
without a joint search.

\subsection{Contributions}
To address this joint control problem, we propose a dual-timescale
quadratic-penalty multi-agent deep Q-network (DT-QP-MADQN) framework for
learning reliable proposals with execution protection. The framework
matches each learning return to its decision period, penalizes proposal
deficits, and checks the joint action before execution.
\begin{itemize}
\item \textbf{Decision-epoch learning with interval returns.}
DT-QP-MADQN preserves slotwise radio decisions while evaluating the
mobility network only at movement epochs. Discounted interval returns
assign the intervening feedback to each movement decision. Making
mobility decisions every 20 slots cuts mobility-network evaluations
by 95\% relative to slotwise mobility decisions.
\item \textbf{Quadratic constraint feedback from original proposals.}
Quadratic feedback improves the worst-UAV DAA and BRID reception
in both test protocols with communication repair disabled.
The learning targets retain proposal reception losses and movement
conflicts even when a shield corrects the corresponding action.
In continuous tests without shields, adding quadratic feedback
raises the mean worst-UAV DAA reception from 6.64\% to 91.48\%.
\item \textbf{Protected execution with lower online search workload.}
With both shields enabled and mobility decisions every 20 slots,
adding quadratic feedback reduces the mean communication-shield
intervention rate from 100\% to 0\% in continuous tests.
Both controllers deliver every required broadcast and record zero
separation violations under the stated tolerance. Bypassing joint
repair reduces mean communication-shield time from 1.950 to
0.743 ms per slot in continuous tests.
\end{itemize}

The remainder of this paper is organized as follows.
Section~\ref{sec:tmc-related} reviews related work.
Section~\ref{sec:model} defines the UAV network and information model.
Section~\ref{sec:problem} formulates constrained decentralized control.
Section~\ref{sec:algorithm} develops DT-QP-MADQN and analyzes its
dual-timescale inference cost. Section~\ref{sec:tmc-evaluation} evaluates constraint
feedback, delivered service, and repair frequency. Section~\ref{conclusions} concludes
the paper.

\section{Related Work}
\label{sec:tmc-related}
Related studies address cooperative UAV radio and mobility control,
dual-timescale resource allocation, and constraint handling through
learning and execution protection.

\subsection{Multi-Agent UAV Communication Control}
Joint radio and mobility control supports UAV communication under
service and energy requirements. Trajectory optimization incorporated
connectivity and battery constraints \cite{11031135}, while
reliability-oriented designs coupled resource allocation, transmission
scheduling, and motion control \cite{10814060}.
Multi-agent approaches extended this coordination to cooperating UAVs.
Federated learning combined link-quality prediction with trajectory
control for data rate, coverage, and fairness \cite{10975132}.
Distributed many-agent actor--critic learning coordinated trajectories
and communication/computation resources for energy-efficient aerial edge
computing \cite{10934003}, and interference-aware policies adapted UAV
deployment and resource allocation in wireless federated learning
\cite{11353036}. Historical context supported cooperative sensing and
transmission under partial observations \cite{11173840}; information
sharing and an attention-based centralized critic supported joint
trajectory and power control \cite{11077748}. Heterogeneous agents for
trajectory and radio control, with parameter sharing within each type,
were used in multi-agent proximal policy optimization (MAPPO) and QMIX
for energy-constrained UAV communications \cite{11370447}.
The present mixed-service problem requires payload sum-rate gains to
coexist with all-recipient DAA/BRID delivery, whose feasibility depends on
the joint radio allocation.

\subsection{Dual-Timescale Wireless Resource Control}
Dual-timescale designs separate slower deployment or provisioning from
faster radio adaptation. Matching and hypergraph-based multi-agent
learning coordinated fast subcarrier and power allocation with slower
aerial-base-station deployment \cite{10778659}. Stochastic optimization
and deep unfolding coupled movable-antenna positioning based on long-term
channel statistics with slotwise beamforming \cite{11455597}.
In vehicle-to-everything (V2X) network slicing, multi-agent policies
assigned inter-slice bandwidth over longer periods, while resource-block
and power allocation responded to short-term demands \cite{10666879}.
Dual-timescale learning also coupled discrete model caching with
continuous resource allocation for edge-generated content services
\cite{11223083}. These studies establish the value of adapting decisions
at different periods. For UAV radio and mobility control, movement also
changes the geometry governing subsequent radio decisions. Its learning
return must therefore capture accrued throughput and proposed separation
conflicts until the next movement decision becomes available.

\subsection{Constrained Learning and Execution Shielding}
Constrained learning incorporates service and operating costs into policy
optimization. Multi-agent policies jointly optimized data acquisition
and UAV trajectories under safety, service, and task-duration requirements
in wireless-powered networks \cite{10700695}. Projection-based policy
updates coordinated association and beamforming while limiting
interference to aerial users \cite{11075965}, and context-aware
constrained RL adapted power scheduling to non-stationary traffic
\cite{11130650}. Quadratic penalties have also been used within RL:
squared deviations in accumulated safety costs guided cooperative
actor--critic navigation \cite{Zhang2022DSAC}, while proximal policy
optimization (PPO) used a quadratic guard tied to QoS operating gates
for downlink power control \cite{Tsourdinis2026RAN}.
Such feedback assigns constraint costs to learning; all-recipient delivery
within a single slot additionally depends on the current joint action.

Execution correction addresses this instantaneous action feasibility.
Teacher-guided wireless control combined analytical peak
age-of-information requirements with power and schedulability correction
\cite{11087615}. A reduced-order cost model enabled \mbox{GenSafe} to
correct actions and improve constraint satisfaction during early learning
\cite{10766903}. In multi-vehicle control, control barrier functions and
a differentiable quadratic program provided a physical safety layer for
learned speed decisions \cite{11164924}.

In a mixed-service swarm, a shield can correct a joint proposal
before transmission, while the learner still needs feedback about
the proposal's deficiencies. This distinction links the reliability
of learned proposals to the frequency of online repair.

\section{System Model}
\label{sec:model}
\subsection{Network Architecture and Services}
The UAV network in Fig.~\ref{fig:system} comprises $N\ge2$ UAVs,
a ground base station indexed by $0$, and ground BRID receivers.
The UAV set is $\mathcal N=\{1,\ldots,N\}$, and the ground-receiver
set $\mathcal G$ is disjoint from $\mathcal N\cup\{0\}$, with
$|\mathcal G|\ge N$. At radio slot $t$, UAV $n$ has position
$\vect p_n[t]$ and residual energy $E_n[t]$, with $E_n[0]>0$.
UAVs maintain a fixed altitude $z_{\rm UAV}$, while ground-receiver
motion is exogenous. Each UAV is assigned one ground receiver
$g_n[t]$: ground receivers are processed in index order, each
selecting its nearest unassigned UAV with deterministic tie breaking.
Processing stops after $N$ associations have been formed.

Each UAV transmits a broadcast stream $\mathrm U$ and a payload
stream $\mathrm R$. The broadcast carries DAA information to other
UAVs and BRID information to the assigned ground receiver, with
receiver sets
\begin{align}
\mathcal R_n^{\rm DAA}&=\mathcal N\setminus\{n\},\notag\\
\mathcal R_n[t]&=\mathcal R_n^{\rm DAA}\cup\{g_n[t]\}.
\label{eq:broadcast-receivers}
\end{align}
A common packet of $D>0$ bits serves both broadcast receiver groups,
while the payload stream delivers backlogged application data to
the gNB.

Time is divided into windows of $T$ radio slots, each of duration
$\Delta t>0$. Radio allocations are selected every slot
$t\in\mathcal T=\{0,\ldots,T-1\}$, and mobility actions only at
$t_k=kH<T$, with integers $H\ge1$ and $k\ge0$. Each broadcast packet
has a one-slot delivery deadline. Proposals use slot-start observations.
At mobility epochs, physical shielding resolves and executes movement
before communication repair. Radio transmission uses the resulting
geometry and receiver associations; ground receivers advance at the
end of the slot.

\subsection{Radio Allocation and Broadcast Reception}
The two streams share the subchannel set $\mathcal B=\{1,\ldots,B\}$,
with bandwidth $W_b>0$ on subchannel $b$. A radio action assigns one
subchannel to each stream and selects its nominal transmit power from
the codebook
\begin{equation}
\mathcal P_{\rm tx}=\{P_1,\ldots,P_{M_P}\},
\quad 0<P_1<\cdots<P_{M_P},
\label{eq:power-codebook}
\end{equation}
with powers expressed in watts. Throughout the radio model,
$s=\mathrm U$ denotes the broadcast stream and $s=\mathrm R$ the payload
stream. Let $\omega_{n,b}^{s}[t]\in\{0,1\}$ denote the subchannel assignment
after any communication repair, and let $p_{n,b}^{s,\rm nom}[t]$
denote nominal power before battery protection. The policy action set
is $\mathcal A_n^{\rm f}=(\mathcal B\times\mathcal P_{\rm tx})^2$,
and each nominal allocation satisfies
\begin{align}
&\sum_b\omega_{n,b}^{s}[t]=1,
\label{eq:stream-assignment}\\
&p_{n,b}^{s,\rm nom}[t]=\omega_{n,b}^{s}[t]P_n^s[t],
\quad P_n^s[t]\in\mathcal P_{\rm tx}.
\label{eq:p1-power}
\end{align}
The action set has $(B|\mathcal P_{\rm tx}|)^2$ elements, one for
each radio Q-network output. Both policy proposals and repaired allocations
satisfy \eqref{eq:stream-assignment}--\eqref{eq:p1-power}; without
communication repair, the selected allocation is the proposal.
Executed power $p_{n,b}^s[t]$ equals nominal power unless battery
protection sets both streams to zero power. A UAV's two streams may
share a subchannel, which other UAVs may also reuse.

Subchannel reuse couples the links through interference. For link
$(n,r)$, let $L_{n,r}[t]$ and $X_{n,r}[t]$ denote path loss and
shadowing in dB. The effective attenuation is
\begin{equation}
A_{n,r}[b,t]=L_{n,r}[t]+X_{n,r}[t]
-20\log_{10}|f_{n,r}[b,t]|,
\label{eq:channel-attenuation}
\end{equation}
where the normalized Rician fading coefficient is
\[
f_{n,r}[b,t]=\sqrt{\frac{K}{K+1}}
+\frac{\widetilde f_{n,r}[b,t]}{\sqrt{K+1}}.
\]
Here $K$ is the linear Rician factor, and the scattered
components $\widetilde f_{n,r}[b,t]\sim\mathcal{CN}(0,1)$ are independent,
so $\mathbb E[|f_{n,r}[b,t]|^2]=1$. The corresponding effective link
gain is
\begin{align}
G_{n,r}[b,t]
&=10^{(-A_{n,r}[b,t]+a_n^{\rm tx}+a_r^{\rm rx}-F_r)/10}\notag\\
&=|f_{n,r}[b,t]|^2
10^{\frac{-L_{n,r}[t]-X_{n,r}[t]+a_n^{\rm tx}+a_r^{\rm rx}-F_r}{10}},
\label{eq:channel-gain}
\end{align}
where $a_n^{\rm tx}$ and $a_r^{\rm rx}$ are antenna gains and $F_r$
is the receiver noise figure, all in dB. This attenuation and gain
model applies to aerial receivers, assigned ground receivers, and
the gNB.

Distances are measured in metres, and the carrier frequency $f_c$ is expressed in GHz. Let $\bar{\vect p}_r[t]$ denote node $r$'s
position during transmission. For UAVs, $\bar{\vect p}_n[t]=\vect p_n[t+1]$
is the executed movement endpoint; ground receivers remain at their
slot-start positions, and the gNB is fixed. Superscript $\mathrm h$ selects horizontal coordinates. The channel
distance is $d_{n,r}^{\rm ch}[t]=\|\bar{\vect p}_n[t]-\bar{\vect p}_r[t]\|_2$.
For the UAV--gNB link,
\begin{align}
L_{n,0}[t]={}&a_0+b_0\log_{10}(d_{n,0}^{\rm ch}[t]+\varepsilon_d)\notag\\
&+c_0^{\rm PL}\log_{10}f_c,
\label{eq:tmc-payload-pathloss}
\end{align}
where $\varepsilon_d>0$ regularizes the distance logarithm.
The broadcast loss model assumes distances below the path-loss
breakpoint $4z_{\rm t}z_{\rm r}f_c10^9/c_0$, where
$z_{\rm t},z_{\rm r}$ are antenna heights and
$c_0=3\times10^8$ m/s. The line-of-sight (LoS) and non-line-of-sight
(NLoS) losses are
\begin{align}
\mathcal L_{\rm L}(d)
&=\begin{cases}
20\log_{10}(4\pi d_0 f_c10^9/c_0),&d\le d_0,\\
\begin{aligned}
a_{\rm L}^{\rm PL}+b_{\rm L}^{\rm PL}\log_{10}(d+\varepsilon_d)\\
{}+c_{\rm L}^{\rm PL}\log_{10}f_c
\end{aligned},&d>d_0,
\end{cases}
\label{eq:tmc-los-pathloss}\\
\mathcal L_{\rm N}(d)
&=a_{\rm N}^{\rm PL}+b_{\rm N}^{\rm PL}\log_{10}(d+\varepsilon_d)\notag\\
&\quad+c_{\rm N}^{\rm PL}\log_{10}f_c.
\label{eq:tmc-nlos-pathloss}
\end{align}
Here $d_0$ is the short-range transition distance. The coefficient
triples $(a_0,b_0,c_0^{\rm PL})$ and
$(a_i^{\rm PL},b_i^{\rm PL},c_i^{\rm PL})$ for $i\in\{\rm L,N\}$
specify the UAV--gNB, LoS, and NLoS path-loss laws, respectively.
For distinct UAVs, the DAA path loss is the weighted dB value
\begin{align}
L_{n,m}[t]={}&q_{\rm L}\mathcal L_{\rm L}(d_{n,m}^{\rm ch}[t])\notag\\
&+(1-q_{\rm L})\mathcal L_{\rm N}(d_{n,m}^{\rm ch}[t]),
\label{eq:tmc-daa-pathloss}
\end{align}
where $q_{\rm L}\in[0,1]$ is the LoS weight. For ground receiver $g$, the BRID path loss is
\begin{equation}
L_{n,g}[t]=
\begin{cases}
\mathcal L_{\rm L}(d_{n,g}^{\rm ch}[t]),&Z_{n,g}[t]=1,\\
\mathcal L_{\rm N}(d_{n,g}^{\rm ch}[t]),&Z_{n,g}[t]=0.
\end{cases}
\label{eq:tmc-brid-pathloss}
\end{equation}
The LoS probability follows the elevation-angle model
\cite{AlHourani2014LAP}:
\begin{align}
\vartheta_{n,g}[t]
&=\frac{180}{\pi}\operatorname{atan2}\!\Bigl(
|z_{\rm UAV}-z_g|,\notag\\
&\qquad\|\bar{\vect p}_n^{\rm h}[t]-\bar{\vect p}_g^{\rm h}[t]\|_2
\Bigr),\notag\\
P_{n,g}^{\rm L}[t]
&=\frac{1}{1+a_{\rm L}\exp[-b_{\rm L}(\vartheta_{n,g}[t]-a_{\rm L})]},
\label{eq:tmc-los-probability}
\end{align}
where $z_g$ is receiver $g$'s height, $\vartheta_{n,g}[t]$ is in degrees,
and $a_{\rm L},b_{\rm L}$ are environment-dependent parameters
\cite{ZhangFanAnsari2018DBS}.
For each BRID link, an independent draw
$U_{n,g}^{(w)}\sim\operatorname{Uniform}(0,1)$ is held throughout
window $w$, with
$Z_{n,g}[t]=\mathbb I\{U_{n,g}^{(w)}<P_{n,g}^{\rm L}[t]\}$.
Visibility therefore responds to the current elevation angle while
retaining the same underlying random variable within a window.

Initial shadowing is zero-mean Gaussian with link-dependent
standard deviation $\sigma_{X,n,r}$.
At successive geometry updates, distinct-endpoint links follow
\begin{align}
X_{n,r}^{+}
&=\alpha_{n,r}X_{n,r}^{-}
+\sqrt{1-\alpha_{n,r}^2}\,\epsilon_{n,r},\notag\\
\alpha_{n,r}
&=\exp\!\left(-\frac{\Delta s_n+\Delta s_r}{d_{\rm cor}^{n,r}}\right),
\label{eq:tmc-shadow-correlation}
\end{align}
where superscripts $-$ and $+$ denote values before and after an
update, and $\Delta s_r$ is node $r$'s actual travel since the preceding
update. The fixed gNB has $\Delta s_0=0$. The decorrelation distance
$d_{\rm cor}^{n,r}$ depends on the link type. The innovation $\epsilon_{n,r}$ is zero-mean Gaussian
with the corresponding shadowing variance. Reciprocal DAA links share
the same shadow state. Actual travel accounts for boundary clipping,
hover, cancelled UAV movements, and ground-receiver reflection.

Path loss and shadowing are updated after executed UAV motion and
after ground-receiver motion. Communication repair and transmission
share the resulting channel state and the same within-slot Rician
realization; a new realization is drawn for the next slot.
For an aerial receiver's own co-channel transmissions, $L_{n,n}$
is the self-coupling loss. Its initial shadowing draw remains fixed,
and its small-scale fading follows the same Rician model.

Broadcast receivers decode the intended packet while treating all
other co-channel streams, including the source UAV's payload, as
noise. Successive interference cancellation (SIC) removes a
successfully decoded stream before decoding the next
stream~\cite{TseViswanath2005Wireless}.
The gNB applies this principle separately to each UAV, with broadcast
decoded before payload. Cancellation of the UAV's own broadcast is
ideal upon successful decoding. Both streams from every other UAV
remain as interference in each stage.

Let $\mathcal I_{n,r,b}^{s}[t]$ contain the active
transmitter--stream pairs $(m,s')\ne(n,s)$ on subchannel $b$, with
$s'\in\{\mathrm U,\mathrm R\}$. For payload decoding at the gNB,
the pair $(n,\mathrm U)$ is removed only when its first-stage
broadcast reception succeeds. Aerial receivers retain their own
co-channel transmissions under the coupling model above. The
signal-to-interference-plus-noise ratio (SINR) is
\begin{equation}
\Gamma_{n,r}^{s}[b,t]=
\frac{G_{n,r}[b,t]p_{n,b}^{s}[t]}
{\sigma_{r,b}^{2}+I_{n,r}^{s}[b,t]},
\label{eq:sinr}
\end{equation}
where $\sigma_{r,b}^2$ is the reference noise power on subchannel $b$
at receiver $r$. Noise and transmit powers are expressed in watts.
The interference remaining at the corresponding decoding stage is
\begin{equation}
I_{n,r}^{s}[b,t]=\sum_{(m,s')\in\mathcal I_{n,r,b}^{s}[t]}
G_{m,r}[b,t]p_{m,b}^{s'}[t].
\label{eq:interference}
\end{equation}
The resulting achievable rate is
\begin{equation}
C_{n,r}^{s}[t]=\sum_{b\in\mathcal B}\omega_{n,b}^{s}[t]W_b
\log_2\big(1+\Gamma_{n,r}^{s}[b,t]\big).
\label{eq:link-rate}
\end{equation}
The aggregate payload rate and broadcast reception indicator are
\begin{align}
R[t]&=\sum_{n\in\mathcal N}C_{n,0}^{\mathrm R}[t],
\label{eq:sum-rate}\\
z_{n,r}[t]&=\mathbb I\{\Delta t C_{n,r}^{\mathrm U}[t]>D\}.
\label{eq:packet-success}
\end{align}
Broadcast reception therefore requires more than $D$ bits within one slot.
At the gNB, the broadcast SINR used to obtain $z_{n,0}[t]$
includes the source UAV's payload on the same subchannel. The two
stages use
\begin{align}
I_{n,0}^{\mathrm U}[b,t]
&=\sum_{m\ne n}\sum_{s'\in\{\mathrm U,\mathrm R\}}
G_{m,0}[b,t]p_{m,b}^{s'}[t]\notag\\
&\quad+G_{n,0}[b,t]p_{n,b}^{\mathrm R}[t],\notag\\
I_{n,0}^{\mathrm R}[b,t]
&=\sum_{m\ne n}\sum_{s'\in\{\mathrm U,\mathrm R\}}
G_{m,0}[b,t]p_{m,b}^{s'}[t]\notag\\
&\quad +(1-z_{n,0}[t])G_{n,0}[b,t]p_{n,b}^{\mathrm U}[t].
\label{eq:tmc-sic-interference}
\end{align}
When $z_{n,0}[t]=0$, the payload decoder treats the broadcast as
noise. When the streams use different subchannels, the same-UAV
interference term on either desired subchannel is zero. The gNB
decoding indicator is used only for cancellation. DAA and BRID
delivery are evaluated at their intended receivers.

To distinguish the two broadcast receiver groups, define the DAA
and BRID reception fractions as
\begin{align}
b_n^{\rm DAA}[t]
 &=\frac{1}{N-1}\sum_{m\in\mathcal R_n^{\rm DAA}}z_{n,m}[t],
\label{eq:daa-reliability}\\
b_n^{\rm BRID}[t]&=z_{n,g_n[t]}[t].
\label{eq:brid-reliability}
\end{align}
Combining these groups gives UAV $n$'s joint reception fraction,
\begin{equation}
b_n[t]=\frac{(N-1)b_n^{\rm DAA}[t]+b_n^{\rm BRID}[t]}{N}.
\label{eq:broadcast-fraction}
\end{equation}
Averaging over UAVs gives the network broadcast fraction,
\begin{align}
B[t]&=\frac1N\sum_n b_n[t]\notag\\
&=\frac{(N-1)\overline b_{\rm DAA}[t]+\overline b_{\rm BRID}[t]}{N},
\label{eq:network-broadcast}
\end{align}
where $\overline b_{\rm DAA}[t]=N^{-1}\sum_n b_n^{\rm DAA}[t]$
and $\overline b_{\rm BRID}[t]=N^{-1}\sum_n b_n^{\rm BRID}[t]$.
Each slot has $N^2$ required receptions; $B[t]=1$ exactly when all succeed.

\subsection{Mobility and Energy Dynamics}
The mobility codebook comprises four horizontal movements and hover:
\begin{equation}
\mathcal U=\{(0,0,0),(0,1,0),(1,0,0),(0,-1,0),(-1,0,0)\}.
\label{eq:mobility-codebook}
\end{equation}
Let $a_n^{\rm s}[k]\in\mathcal A_n^{\rm s}=\{0,\ldots,4\}$ index
these directions in the listed order, with corresponding vector
$\vect u_n[k]\in\mathcal U$. On the fixed-altitude flight region
$\mathcal Q=\mathcal Q_{\rm h}\times\{z_{\rm UAV}\}$, where
$\mathcal Q_{\rm h}$ is a horizontal rectangle, a mobility action
proposes the position
\begin{equation}
\vect p_n^{\rm prop}[t+1]=
\begin{cases}
\operatorname{proj}_{\mathcal Q}(\vect p_n[t]+\delta\vect u_n[k]),
 &t=t_k,\\
\vect p_n[t],&\text{otherwise},
\end{cases}
\label{eq:position-update}
\end{equation}
with $\delta=v_{\rm UAV}H\Delta t$, where $v_{\rm UAV}$ is the
nominal UAV speed.
Projection clips horizontal coordinates to the region boundary and
preserves altitude. Mobility is represented by discrete position updates at decision
epochs, with positions fixed between epochs. Physical shielding resolves
the joint movement proposal before execution, with cancelled UAVs
remaining at their current positions. Inter-UAV separation is
\begin{equation}
d_{nm}[t]=\|\vect p_n[t]-\vect p_m[t]\|_2,
\quad n\ne m,
\label{eq:separation}
\end{equation}
and $d_{nm}^{\rm prop}[t+1]$ denotes proposed endpoint distance.
Linear interpolation between successive endpoints gives the
geometric swept-separation diagnostic
\begin{equation}
\begin{aligned}
d_{nm}^{\rm sw}[t]=\min_{\tau\in[0,1]}\big\|
&(1-\tau)(\vect p_n[t]-\vect p_m[t])\\
&+\tau(\vect p_n[t+1]-\vect p_m[t+1])\big\|_2.
\end{aligned}
\label{eq:tmc-swept-distance}
\end{equation}
The endpoint target in \eqref{eq:p1-distance} applies at slot
boundaries, while $d_{nm}^{\rm sw}[t]$ assesses the connecting
segments.

Each ground receiver moves at a fixed speed along one horizontal
axis. Away from the region boundary, receiver $g$'s heading-axis
coordinate updates at each executed slot as
\begin{equation}
x_g[t+1]=x_g[t]+s_g[t]v_g\Delta t,
\label{eq:tmc-terminal-motion}
\end{equation}
where $s_g[t]\in\{-1,1\}$ specifies the heading sign. If a step
reaches or crosses the region boundary, its overshoot is reflected at that
boundary and the heading reverses. The orthogonal coordinate is
unchanged.

Each executed slot draws operating energy $\epsilon_o=P_o\Delta t$
and transmission energy from the UAV battery, where $P_o$ is the
constant operating power:
\begin{align}
e_n[t]&=\epsilon_o+\Delta t\sum_{b\in\mathcal B}
\big(p_{n,b}^{\mathrm U}[t]+p_{n,b}^{\mathrm R}[t]\big),
\label{eq:slot-energy}\\
E_n[t+1]&=E_n[t]-e_n[t].
\label{eq:energy-dynamics}
\end{align}
When enabled, the physical guard checks operating and transmission
expenditure against the reserve $E_n^{\min}$ before execution. An operating-energy shortfall ends the current window
without changing positions or batteries.

\subsection{Shared CSI and Agent-Specific Geometry}
\label{subsec:local-information}
A pre-allocated orthogonal control channel outside the optimized
subchannel set carries DAA-style position telemetry and receiver CSI
reports. Reports from the UAVs, ground
receivers, and gNB are assumed available to all UAVs before each
radio decision. The model assumes accurate CSI and reliable control
exchange with negligible delay and signalling overhead.

Before proposal selection, shared CSI provides the slot-start
attenuation snapshot $A_{n,r}^{\rm obs}[b,t]$, evaluated using
\eqref{eq:channel-attenuation} at the current geometry. Following
movement, refreshed CSI and receiver associations support communication
repair and transmission through the same control channel. Both stages
use the same within-slot Rician realization.
The vector $\vect\chi^{\mathrm U}[t]$ concatenates the flattened
UAV-to-ground-receiver tensor
$(A_{n,g}^{\rm obs}[b,t])_{n\in\mathcal N,g\in\mathcal G,b\in\mathcal B}$
and UAV-to-UAV tensor
$(A_{n,m}^{\rm obs}[b,t])_{n,m\in\mathcal N,b\in\mathcal B}$,
including the aerial self-coupling entries. The vector
$\vect\chi^{\mathrm R}[t]$ flattens the UAV--gNB array
$(A_{n,0}^{\rm obs}[b,t])_{n\in\mathcal N,b\in\mathcal B}$.
Entries are ordered by transmitter, receiver, and subchannel, with
subchannel varying fastest. The two vectors contain $NB(|\mathcal G|+N)$
and $NB$ entries, respectively.
Let $\vect p_n^{\rm h}[t]$ and $\vect p_0^{\rm h}$ denote the
horizontal positions of UAV $n$ and the gNB, respectively.
Position telemetry supplies the relative geometry vector
\begin{equation}
\begin{aligned}
\vect\xi_n[t]=\big(&
(\vect p_m^{\rm h}[t]-\vect p_n^{\rm h}[t])_{m\in\mathcal N\setminus\{n\}},\\
&\vect p_0^{\rm h}-\vect p_n^{\rm h}[t]\big).
\end{aligned}
\label{eq:local-geometry}
\end{equation}
Neighbor vectors are ordered by increasing UAV index, with horizontal
$x$ and $y$ offsets in metres, followed by the vector toward the gNB.
The resulting $2N$ entries jointly specify neighbor distances and
bearings and the gNB direction in the global coordinate frame.
The radio and mobility networks use the corresponding inputs:
\begin{align}
o_n[t]&=(\vect\chi^{\mathrm U}[t],\vect\chi^{\mathrm R}[t],
\vect\xi_n[t]),
\label{eq:local-fast-observation}\\
o_n^{\rm fast}[t]&=o_n[t],\qquad
 o_n^{\rm slow}[k]=\vect\xi_n[t_k].
\label{eq:local-slow-observation}
\end{align}
The mobility network maps this relative geometry to five discrete
movement proposals, while the radio network adapts subchannels and
powers using shared CSI and the same geometry vector.
Training follows centralized training with decentralized execution
(CTDE): a joint environment supplies network throughput and constraint
feedback, while each UAV updates its own radio and mobility Q-networks.
At execution, the UAVs independently select action proposals from their
corresponding inputs. Physical shielding $S_{\rm p}$ uses positions and
batteries, while communication repair $S_{\rm c}$ coordinates the joint radio allocation
using shared CSI.

\section{Problem Formulation}
\label{sec:problem}
\subsection{Decentralized Radio and Mobility Policies}
\label{subsec:policy-class}
Let $\mathcal H_n^{\rm f}[t]$ and $\mathcal H_n^{\rm s}[k]$ denote
UAV $n$'s observation and action histories at radio and mobility
decision epochs, respectively. Joint actions and histories collect
the corresponding per-UAV quantities. Distributed action selection gives
the factorized proposal policies
\begin{align}
\pi^{\rm f}(\vect a^{\rm f}[t]\mid\mathcal H^{\rm f}[t])
 &=\prod_n\pi_n^{\rm f}(a_n^{\rm f}[t]\mid\mathcal H_n^{\rm f}[t]),
\label{eq:fast-policy-factorization}\\
\pi^{\rm s}(\vect a^{\rm s}[k]\mid\mathcal H^{\rm s}[k])
 &=\prod_n\pi_n^{\rm s}(a_n^{\rm s}[k]\mid\mathcal H_n^{\rm s}[k]).
\label{eq:slow-policy-factorization}
\end{align}
Let $\Pi_{\rm dec}$ denote the resulting class of factorized radio and
mobility proposal policies. DT-QP-MADQN selects proposals from the
current inputs in
\eqref{eq:local-fast-observation}--\eqref{eq:local-slow-observation}
at the radio and mobility epochs defined in Section~\ref{sec:model}.
The executed actions also depend on the chosen communication and
physical shields.

\subsection{Throughput Objective and Service Targets}
Let $r[t]=R[t]/R_{\rm ref}$, where $R_{\rm ref}>0$ is a reference payload rate and $0<\gamma<1$ is the discount factor. 
For a proposal policy $\pi\in\Pi_{\rm dec}$ and an
initial-state distribution $\mu_0$, the objective $J(\pi)$ measures the
expected discounted payload throughput achieved under a fixed shielding
configuration. The service targets apply to the executed transmissions
and the resulting battery levels and UAV positions.
\begin{subequations}\label{eq:problem-uav}
\begin{align}
J(\pi)&=\mathbb E_{\mu_0,\pi,S_{\rm p},S_{\rm c}}\!
\left[\sum_{t\in\mathcal T}\gamma^t r[t]\right],
\label{eq:p1-objective}\\
\text{targets:}\quad& b_n[t]\ge\eta_{\min},\quad \forall n,t,
\label{eq:p1-broadcast}\\
&E_n[t+1]\ge E_n^{\min},\quad \forall n,t,
\label{eq:p1-reserve}\\
&d_{nm}[t]\ge d_{\min},\quad n<m,\ t=0,\ldots,T,
\label{eq:p1-distance}\\
\text{domains:}\quad&a_n^{\rm f}[t]\in\mathcal A_n^{\rm f},\quad
 a_n^{\rm s}[k]\in\mathcal A_n^{\rm s},\notag\\
&\vect p_n[t]\in\mathcal Q,\quad\forall n,t,k.
\label{eq:p1-domains}
\end{align}
\end{subequations}
The discounted return uses normalized throughput, whereas evaluation
reports the undiscounted mean payload rate in Mbps/UAV, defined in
\eqref{eq:tmc-test-throughput}.
The broadcast target $\eta_{\min}\in[0,1]$ specifies the required
fraction of receptions per UAV. For full delivery ($\eta_{\min}=1$),
the target reduces to
\begin{equation}
b_n^{\rm DAA}[t]=b_n^{\rm BRID}[t]=1,\quad\forall n,t.
\label{eq:p1-service-reliability}
\end{equation}
The minimum separation $d_{\min}>0$ applies at every slot boundary,
including $t=0$ and $t=T$. The swept-distance diagnostic
\eqref{eq:tmc-swept-distance} assesses the connecting segments. Codebooks and projection enforce
the action and position domains, while battery protection may set
executed power to zero. Finite transmit powers can leave required
links in outage, so the service targets need not be jointly feasible.

All UAVs share the normalized network throughput reward $r[t]$ and
the common objective $J(\pi)$.
Battery evolution couples slots, while co-channel interference and
separation couple the agents. The two learners use control-specific
penalized rewards as surrogates for this cooperative service objective.
At the same executed throughput and battery penalty, a smaller reception deficit before repair gives a higher radio learning reward when the broadcast penalty is active. This encourages proposals that can pass the reception check without a joint search.
An energy stop ends the window; unexecuted nominal slots contribute zero throughput and reception to its criterion.

\subsection{Broadcast, Energy, and Separation Feedback}
Let $B^{\rm prop}[t]$ denote the network reception fraction of the
original joint radio proposal, evaluated after physical preparation
using the same geometry, receiver associations, CSI, Rician realization,
and battery guard as transmission. The executed fraction $B[t]$
continues to measure delivered service.
For the full-delivery target, radio and mobility learning use the following nonnegative feedback
for UAV $n$ at an executed slot:
\begin{align}
h^B[t]&=1-B^{\rm prop}[t],\notag\\
h_n^E[t]&=\pos{(E_n^{\min}-E_n[t+1])/E_n[0]},\notag\\
h_n^D[t]&=\sum_{m\ne n}\phi_D(d_{nm}^{\rm prop}[t+1]),
\label{eq:training-residual}
\end{align}
where $\pos{x}=\max\{x,0\}$ and $\phi_D$ assigns a nonnegative
separation deficit to each proposed pair distance.
The system objective in \eqref{eq:p1-objective} values
delivered payload, so the throughput reward $r[t]$ is computed from the
executed radio allocation. The radio learners use the shared broadcast
deficit $h^B[t]$ from the original proposal before communication repair.
This preserves feedback on receptions that the proposal would miss
even when the shield restores delivery. Radio learning also uses the
UAV's executed battery deficit. 
Mobility learning
uses aggregate proposed-separation deficits before physical correction,
so corrected proposals retain their constraint feedback.
Subsequent inputs follow actual execution.
Each agent receives the vector
$\vect h_n[t]=(h^B[t],h_n^E[t],h_n^D[t])$.
At a pre-execution battery stop, throughput and reception are zero,
giving $h^B[t]=1$, while proposed-separation feedback is zero.

Let $z_{n,r}^{\rm prop}[t]$ apply \eqref{eq:packet-success} to the
original radio proposal on this physically prepared state. At the
strict broadcast threshold,
\begin{equation}
h^B[t]=\frac1{N^2}\sum_n\sum_{r\in\mathcal R_n[t]}
\big(1-z_{n,r}^{\rm prop}[t]\big).
\label{eq:broadcast-service-residual}
\end{equation}
This deficit vanishes exactly when the proposal satisfies all required
DAA and BRID receptions. Successful repair can give $B[t]=1$ while
$h^B[t]>0$; without communication repair, $B^{\rm prop}[t]=B[t]$.

\section{Dual-Timescale Learning with Quadratic Penalties}
\label{sec:algorithm}
DT-QP-MADQN combines slotwise radio proposals with mobility proposals
selected every $H$ slots. The two Q-networks learn from one-slot and
movement-interval returns, respectively, using control-specific
quadratic costs. Enabled shields check or correct the joint proposal
before execution. Radio and mobility exploration are sampled independently.
Radio exploration retains a nonzero probability of testing alternative
allocations as the other agents' policies change.

\subsection{Control-Specific Quadratic Penalties}
Let $j$ count minibatch learning calls for agent $n$, and write its
three coefficients as $\rho_{n,j}^B$, $\rho_{n,j}^E$, and
$\rho_{n,j}^D$. The radio and mobility quadratic costs are
\begin{align}
P_{n,j}^{\rm f}[t]
 &=\tfrac12\left[\rho_{n,j}^B(h^B[t])^2
 +\rho_{n,j}^E(h_n^E[t])^2\right],\notag\\
P_{n,j}^{\rm s}[t]&=\tfrac12\rho_{n,j}^D(h_n^D[t])^2.
\label{eq:qp-costs}
\end{align}
The cross terms in $(h_n^D[t])^2$ increase the cost when several
proposed conflicts involve the same UAV.

Each learner subtracts its corresponding quadratic cost from the
common throughput reward $r[t]$. The shared broadcast deficit makes
each radio learner account for network-wide proposal reception losses,
including those corrected before transmission.

\subsection{Slotwise Radio and Decision-Epoch Mobility Learning}
\label{subsec:duration-targets}
For UAV $n$, let $\theta_n^{\rm f}$ and $\theta_n^{\rm s}$ parameterize
its radio and mobility Q-networks, with target parameters
$\widehat\theta_n^{\rm f}$ and $\widehat\theta_n^{\rm s}$.
Each replay entry stores the original radio proposal $a_\ell^{\rm f}$,
mobility index $a_\ell^{\rm s}$, normalized throughput reward $r_\ell$,
constraint feedback in \eqref{eq:training-residual}, current and subsequent
inputs, and a terminal indicator $\zeta_\ell$. For a slot $t$, the inputs are
$o_\ell=o_n[t]$ and $o_\ell'=o_n[t+1]$.
The terminal indicator is one at a window end or energy stop.
A pre-execution stop retains the current input as its successor;
a window-end successor precedes resource refresh. Neither carries
continuation value. The mobility index is in $\mathcal A_n^{\rm s}$
at movement epochs and is $-1$ otherwise, with $0$ denoting hover.

Each mobility decision at $t_\ell$ proposes one movement, subject to
any enabled execution protection; no further movement is commanded
until the next mobility epoch. Its learning
transition spans the $0\le L_\ell\le H$ executed radio slots up
to that epoch or termination. Following the semi-Markov return construction
\cite{BradtkeDuff1994SMDP}, define
\begin{align}
\mathcal R_\ell^{\rm s}
 &=\sum_{i=0}^{L_\ell-1}\gamma^i r[t_\ell+i],\notag\\
\mathcal C_{n,\ell}^{\rm s}
 &=\sum_{i=0}^{L_\ell-1}\gamma^i\big(h_n^D[t_\ell+i]\big)^2.
\label{eq:slow-interval-return}
\end{align}
The interval successor is $\vect\xi_\ell^+=\vect\xi_n[t_\ell+L_\ell]$;
its terminal indicator $\zeta_\ell^{\rm s}$ is one if the interval
ends at a window boundary or energy stop. An energy stop before any
radio execution gives $L_\ell=0$ and zero interval reward and cost.
Mobility replay therefore
associates each original movement with its completed interval's
reward, squared constraint feedback, duration, and successor geometry.

Radio replay uses circular replacement in a buffer of capacity $C$.
After UAV $n$ has collected $c_n$ radio transitions,
$|\mathcal D_n|=\min\{c_n,C\}$. Learning begins after more than
$C_{\rm w}$ radio transitions, where $C_{\rm w}$ is the replay
warm-up threshold. An indexed minibatch $\mathcal M_{n,j}$
contains $M$ entries sampled uniformly with replacement from
$\mathcal D_n$; repeated samples retain individual minibatch indices.
The number of completed movement-decision entries in this radio
minibatch sets the mobility sample count $m_{n,j}^{\rm s}$.
Completed mobility intervals are retained separately in the full-history
archive $\mathcal D_n^{\rm s}$. Its recent subset
$\mathcal D_{n,\rm rec}^{\rm s}$ retains up to $C_{\rm rec}$ of the
most recently completed intervals. The mobility minibatch $\mathcal M_{n,j}^{\rm s}$ draws a
fraction $q_{\rm rec}$ of its entries uniformly from this subset and
the remaining fraction uniformly from the full archive, both with replacement. The full archive includes
recent intervals; before the recent pool fills, the two sources coincide.
Integer allocations are balanced across successive minibatches, and
mobility sampling uses an agent-specific random stream.
This preserves the mobility sample and update budget while retaining
earlier constraint feedback. The radio cost
$P_{n,j,\ell}^{\rm f}$ uses stored feedback and the current
coefficients in \eqref{eq:qp-costs}. Its one-slot target is
\begin{equation}
\begin{aligned}
y_{n,j,\ell}^{\rm f}&=r_\ell-P_{n,j,\ell}^{\rm f}\\
&\quad+\gamma(1-\zeta_\ell)\max_{a'\in\mathcal A_n^{\rm f}}
Q_{\widehat\theta_n^{\rm f}}(o_\ell',a').
\end{aligned}
\label{eq:fast-target}
\end{equation}
For $\ell\in\mathcal M_{n,j}^{\rm s}$, the mobility target is
\begin{equation}
\begin{aligned}
y_{n,j,\ell}^{\rm s}
 &=\mathcal R_\ell^{\rm s}
 -\tfrac12\rho_{n,j}^D\mathcal C_{n,\ell}^{\rm s}\\
 &\quad+\gamma^{L_\ell}(1-\zeta_\ell^{\rm s})
 \max_{a'\in\mathcal A_n^{\rm s}}
 Q_{\widehat\theta_n^{\rm s}}(\vect\xi_\ell^+,a').
\end{aligned}
\label{eq:slow-target}
\end{equation}
This temporal-difference (TD) target uses the semi-Markov
Q-learning return~\cite{BradtkeDuff1994SMDP,SuttonPrecupSingh1999Options}
with the successor geometry as the mobility network input. It
discounts each slot's reward and squared separation deficit within
the interval. A nonterminal interval bootstraps at the next mobility
decision with discount $\gamma^{L_\ell}=\gamma^H$. A terminal interval
uses only its accumulated feedback, including when it ends early.
For $H=1$, an executed interval gives a one-slot target.

The radio loss and, for a nonempty $\mathcal M_{n,j}^{\rm s}$,
the mobility loss are
\begin{align}
\mathcal E_{n,j}^{\rm f}
 &=\frac1M\sum_{\ell\in\mathcal M_{n,j}}
 \left(Q_{\theta_n^{\rm f}}(o_\ell,a_\ell^{\rm f})-y_{n,j,\ell}^{\rm f}\right)^2,
 \notag\\
\mathcal E_{n,j}^{\rm s}
 &=\frac1{|\mathcal M_{n,j}^{\rm s}|}\sum_{\ell\in\mathcal M_{n,j}^{\rm s}}
 \left(Q_{\theta_n^{\rm s}}(\vect\xi_\ell,a_\ell^{\rm s})-y_{n,j,\ell}^{\rm s}\right)^2,
\label{eq:td-loss}
\end{align}
where $\vect\xi_\ell=\vect\xi_n[t_\ell]$ is the geometry at the
original movement decision.
Adam updates the radio network at each learning call and the mobility
network whenever $m_{n,j}^{\rm s}>0$, using learning rate $\alpha$.
Thus, the movement period determines the duration of a mobility
transition, while gradient updates follow replay sampling.
Within each UAV, both target networks are synchronized every
$C_{\rm tar}$ learning calls using a counter that continues across
training windows.

\subsection{Penalty-Coefficient Updates}
\label{subsec:penalty-adaptation}
Broadcast coefficients are shared across agents and held fixed within
training stages. The warm-up lasts $W_{\rm B,0}$ complete windows
and each subsequent stage lasts $W_{\rm B}$ complete windows.
Let $k$ index the stages and let
$\mathcal T_k$ contain their executed slots. The update is
\begin{equation}
\rho_{k+1}^B=
\begin{cases}
\min\{\rho_{\max},\kappa_B\rho_k^B\},
 &\exists t\in\mathcal T_k:\ h^B[t]>0,\\
\rho_k^B,&\text{otherwise}.
\end{cases}
\label{eq:broadcast-penalty-update}
\end{equation}
Here $\kappa_B>1$ is the broadcast coefficient growth factor.
The initial coefficient is retained throughout the warm-up, and
$\rho_{n,j}^B$ denotes the coefficient of the current stage at learning
call $j$. Only fully executed training windows advance this schedule.
Stage violations use the pre-repair deficit $h^B[t]$, so successful
communication correction does not suppress coefficient growth.

The battery coefficient retains the minibatch update
\begin{equation}
\rho_{n,j+1}^E=
\begin{cases}
\min\{\rho_{\max},\kappa\rho_{n,j}^E\},
 &\sum_{\ell\in\mathcal M_{n,j}}h_{n,\ell}^E>0,\\
\rho_{n,j}^E,&\text{otherwise},
\end{cases}
\label{eq:penalty-update}
\end{equation}
with growth factor $\kappa>1$ and finite cap $\rho_{\max}$. The separation
coefficient responds to squared deficits in sampled, completed
mobility intervals:
\begin{equation}
\rho_{n,j+1}^D=
\begin{cases}
\min\{\rho_{\max},\kappa\rho_{n,j}^D\},
 &\displaystyle\sum_{\ell\in\mathcal M_{n,j}^{\rm s}}
 \mathcal C_{n,\ell}^{\rm s}>0,\\
\rho_{n,j}^D,&\text{otherwise}.
\end{cases}
\label{eq:distance-penalty-update}
\end{equation}
Battery and separation coefficients increase only when their sampled
feedback contains a violation, following the gradient steps. Broadcast
updates instead use complete training stages in
\eqref{eq:broadcast-penalty-update}.

\subsection{Physical Shielding and Joint Communication Repair}
\label{subsec:joint-protection}
When enabled, the physical shield $S_{\rm p}$ verifies the joint
movement endpoints before execution. Let $d_{\rm chk}$ denote the
separation threshold used for the check. For each pair closer
than $d_{\rm chk}$, the shield replaces the retained movements of
the involved UAVs with hover and rechecks all joint endpoint distances. Every
prediction uses the same slot-start positions; cancelled movements
remain at hover, and the joint movement is executed only after all
endpoint distances satisfy $d_{\rm chk}$.

With $d_{nm}[t]\ge d_{\rm chk}$ for every pair, each unsuccessful round
cancels at least one previously retained movement, since joint hover
preserves the current separation. There are therefore at most $N$
movement cancellations and $N+1$ verification rounds, yielding
$d_{nm}[t+1]\ge d_{\rm chk}$ for every pair. Mobility feedback retains
the original proposal distances in \eqref{eq:training-residual}.
Evaluation additionally measures the swept-distance diagnostic
\eqref{eq:tmc-swept-distance} along the executed connecting segments.

With physical shielding enabled, the battery guard first checks
whether every UAV can pay the next slot's operating energy. If any
cannot, the window ends before execution. Otherwise, both streams
of a UAV are silenced if its requested slot expenditure would cross
$E_n^{\min}$. The resulting powers determine SINR and battery
depletion, and \eqref{eq:training-residual} uses the battery state
after protection.

The communication shield $S_{\rm c}$ checks every DAA and BRID
reception at the executed geometry and retains a radio proposal
that satisfies all targets. For $B\ge N$, repair otherwise searches
one-to-one UAV-to-subchannel assignments. Each UAV's two streams share
its assigned subchannel. The power pairs in $\mathcal P_{\rm tx}^2$
are evaluated jointly using
\eqref{eq:sinr}--\eqref{eq:link-rate} and
\eqref{eq:tmc-sic-interference}. Broadcast reception retains payload
interference, while the gNB payload score uses successful SIC or
the corresponding fallback rate. Orthogonal UAV assignments remove inter-UAV
interference within this candidate family. With physical shielding
enabled, affordability is also required for feasibility. A candidate
subchannel
and power pair is feasible only if it simultaneously satisfies all
DAA and BRID reception thresholds. For each UAV--subchannel combination,
one power pair is retained according to the reception and modification
priorities below; the resulting joint assignments are then compared.
Within this restricted candidate family, feasible allocations are ranked by
fewer
changed radio components, smaller power-index deviation, and higher
payload rate, in that priority.

If no assignment succeeds, fallback ranking first maximizes the
successful reception count and then the minimum delivered-bit ratio
(received bits divided by $D$ over all required DAA and BRID receptions),
followed by the same edit, power-index, and throughput criteria.
The fallback replaces the original proposal only if its
reception-count/minimum-ratio pair strictly improves on that of the
original proposal in lexicographic order; otherwise, the proposal is
retained. Communication repair and transmission share the channel
state and Rician realization after movement. Reception under the
selected allocation is evaluated using the execution SINR model.

\begin{algorithm}[!t]
\small
\caption{DT-QP-MADQN}
\label{alg:tmc-qp}
\KwIn{$\mathcal N,T,H,W_{\rm tr},\gamma,\alpha,C_{\rm tar}$;
$C,M,C_{\rm w},C_{\rm rec},q_{\rm rec}$;
exploration schedule $\epsilon$ and $\epsilon_{\min}^{\rm f},q_{\rm loc}$;
initial coefficients, $\rho_{\max},\kappa,\kappa_B,W_{\rm B,0},W_{\rm B}$;
initial-state distribution $\mu_0$, window reset rule, penalty and shield settings.}
\ForEach{$n\in\mathcal N$}{
Initialize online and target networks and penalty coefficients\;
$\mathcal D_n,\mathcal D_n^{\rm s}\leftarrow\varnothing$,
$c_n\leftarrow0$, $j_n\leftarrow0$\;
}
Initialize the environment according to $\mu_0$\;
\For{$W_{\rm tr}$ training windows}{
Apply the window reset rule and obtain observations\;
\For{$t=0,\ldots,T-1$}{
\ForEach{$n\in\mathcal N$ independently}{
Select $a_n^{\rm f}$ by the radio exploration rule using
$Q_{\theta_n^{\rm f}}(o_n^{\rm fast}[t],\cdot)$; set $a_n^{\rm s}\leftarrow-1$\;
\lIf{$t\bmod H=0$}{
$a_n^{\rm s}\leftarrow\epsilon\text{-greedy}
(Q_{\theta_n^{\rm s}},o_n^{\rm slow}[t/H])$ (independent draw)}
}
\If{the operating-energy check permits execution or is disabled}{
Record proposed pair distances; apply configured movement protection\;
Execute mobility and update associations and channel gains\;
Evaluate $B^{\rm prop}[t]$; apply configured communication protection
and execute the resulting radio action\;
}
Obtain $r[t]$, next inputs, $\zeta$, and feedback by
\eqref{eq:training-residual} and its energy-stop convention\;
\ForEach{$n\in\mathcal N$}{
Store the proposal transition in $\mathcal D_n$;
$c_n\leftarrow c_n+1$\;
Update interval returns by \eqref{eq:slow-interval-return} over executed
steps; append completed intervals to $\mathcal D_n^{\rm s}$ and update
$\mathcal D_{n,\rm rec}^{\rm s}$\;
\If{$c_n>C_{\rm w}$}{
$\mathcal M_{n,j_n}\sim\operatorname{Unif}(\mathcal D_n)^M$;
$m_{n,j_n}^{\rm s}\leftarrow$ number of completed mobility anchors
in $\mathcal M_{n,j_n}$\;
$\mathcal M_{n,j_n}^{\rm s}\leftarrow
\operatorname{Sample}_{q_{\rm rec}}
(\mathcal D_{n,\rm rec}^{\rm s},\mathcal D_n^{\rm s};m_{n,j_n}^{\rm s})$\;
\lIf{$j_n\bmod C_{\rm tar}=0$}{
$(\widehat\theta_n^{\rm f},\widehat\theta_n^{\rm s})
\leftarrow(\theta_n^{\rm f},\theta_n^{\rm s})$}
$\theta_n^{\rm f}\leftarrow\operatorname{Adam}_{\alpha}
(\theta_n^{\rm f},\nabla\mathcal E_{n,j_n}^{\rm f})$
via \eqref{eq:fast-target}, \eqref{eq:td-loss}\;
\lIf{$\mathcal M_{n,j_n}^{\rm s}\ne\varnothing$}{
$\theta_n^{\rm s}\leftarrow\operatorname{Adam}_{\alpha}
(\theta_n^{\rm s},\nabla\mathcal E_{n,j_n}^{\rm s})$
via \eqref{eq:slow-target}, \eqref{eq:td-loss}}
If enabled, update $\rho^E,\rho^D$ by
\eqref{eq:penalty-update}--\eqref{eq:distance-penalty-update}\;
$j_n\leftarrow j_n+1$\;
}
}
\lIf{$\zeta=1$}{break}
}
Advance enabled broadcast schedule by \eqref{eq:broadcast-penalty-update};
set $\epsilon$ for the next window\;
}
\KwOut{$\{Q_{\theta_n^{\rm f}},Q_{\theta_n^{\rm s}}\}_{n\in\mathcal N}$.}
\end{algorithm}

\subsection{Multi-Agent Training and Decentralized Execution}
\label{subsec:tmc-training}
Algorithm~\ref{alg:tmc-qp} summarizes proposal selection, configured
execution protection, and the two Q-network updates. The branch
costs are defined in \eqref{eq:qp-costs}. A fixed protection
configuration governs environment interaction during training.
The radio exploration probability is
$\epsilon_{\rm f}=\max\{\epsilon,\epsilon_{\min}^{\rm f}\}$.
With probability $\epsilon_{\rm f}$, the radio policy explores.
It changes one uniformly chosen component of the greedy action to
another legal value with probability $q_{\rm loc}$, or samples the
full action uniformly with probability $1-q_{\rm loc}$.
Otherwise, the radio action is greedy. Mobility uses an independent
$\epsilon$-greedy draw at its decision epochs. The training budget
$W_{\rm tr}$ counts windows. When penalties are disabled, all coefficients
are set to zero and their updates are skipped.

At deployment, fixed networks produce greedy proposals at their
respective action periods. Execution protection can be selected
independently of the training configuration, allowing shields to protect
policies learned without action correction. Proposal selection remains
distributed, while communication repair coordinates the joint radio
allocation when activated.

\subsection{Dual-Timescale Inference Cost Analysis}
\label{subsec:inference-cost}

Each UAV scores its $|\mathcal A_n^{\rm f}|$ radio actions every slot
and its $|\mathcal A_n^{\rm s}|$ mobility actions at each mobility epoch.
The joint proposal space then contains
$\prod_n|\mathcal A_n^{\rm f}||\mathcal A_n^{\rm s}|$ combinations,
while factorized inference
evaluates each UAV's radio and mobility networks. For the chosen
architectures and input dimensions, let $\mathcal C_{\rm f}$ and $\mathcal C_{\rm s}$
be the costs of one radio and one mobility network inference.
Over a complete window, greedy action selection has aggregate
network-inference cost
\begin{equation}
N\big(T\mathcal C_{\rm f}+\lceil T/H\rceil\mathcal C_{\rm s}\big).
\label{eq:inference-cost}
\end{equation}
Each UAV makes $T$ radio evaluations and $\lceil T/H\rceil$ mobility
evaluations. Gradient updates follow the replay schedule in
Section~\ref{subsec:duration-targets}.

Execution protection has distinct computational roles. Each physical-shield
verification round evaluates all UAV pairs in $O(N^2)$ operations.
At most $N+1$ rounds give a worst-case cost of $O(N^3)$ per mobility epoch, while
slots without movement require one $O(N^2)$ check. Over a window,
physical screening therefore costs
$O(TN^2+\lceil T/H\rceil N^3)$.
For communication repair, evaluating all power pairs for every
UAV--subchannel combination costs $O(N^2B|\mathcal P_{\rm tx}|^2)$,
including the $N-1$ DAA receivers and one BRID receiver per UAV.
For $B\ge N$, ranking the $B!/(B-N)!$ one-to-one assignments
requires $O(N B!/(B-N)!)$ operations. Including the proposal and
selected-allocation SINR checks, the worst-case repair cost per slot is
$O(N^3B+N^2B|\mathcal P_{\rm tx}|^2+N B!/(B-N)!)$.
The assignment count grows as $N!$ when $B=N$. The shield searches
these assignments only when the proposal fails the joint reception check.

\FloatBarrier

\section{Numerical Results}
\label{sec:tmc-evaluation}
The experiments evaluate quadratic feedback, communication and
physical shielding, and the interaction between movement frequency
and learned service. Multi-agent proximal policy optimization with
quadratic penalties (QP-MAPPO) and centralized throughput bounds
provide references for the resulting service--throughput operating
points.

\begin{table*}[t]
\centering
\caption{Network and learning parameters}
\label{tab:tmc-simulation}
\footnotesize
\setlength{\tabcolsep}{3pt}
\renewcommand{\arraystretch}{1.05}
\begin{tabular*}{\textwidth}{@{\extracolsep{\fill}}>{\raggedright\arraybackslash}p{.27\textwidth}>{\raggedright\arraybackslash}p{.20\textwidth}>{\raggedright\arraybackslash}p{.25\textwidth}>{\raggedright\arraybackslash}p{.20\textwidth}@{}}
\toprule
\multicolumn{2}{c}{\emph{Network and services}} & \multicolumn{2}{c}{\emph{Q-network training}}\\
\cmidrule(lr){1-2}\cmidrule(lr){3-4}
Parameter & Value & Parameter & Value\\
\midrule
UAVs / receivers / subchannels & 5 / 5 / 5 & Radio / mobility input size & 285 / 10\\
Region / UAV altitude & $200\times200$ m / 150 m & Hidden layers & $128,128$\\
Carrier $f_c$ / bandwidth $W_b$ & 3.5 GHz / 4 MHz & Activation & rectified linear unit (ReLU)\\
Slot $\Delta t$ / default $H$ & 1 ms / 20 slots & Radio replay / minibatch ($C,M$) & 50,000 / 1024\\
UAV speed $v_{\rm UAV}$ / $d_{\min}$ & 10 m/s / 30 m & Adam learning rate $\alpha$ & $2\times10^{-5}$\\
Power codebook / radio actions & 0, 15, 23 dBm / 225 & Target update period $C_{\rm tar}$ & 100 learning calls\\
Broadcast packet / deadline & 8000 bits / 1 ms & Replay threshold $C_{\rm w}$ & 10,240 transitions\\
Slots per window / discount & 100 / 0.95 & Initial penalty / cap & 0.05 / $10^5$\\
Operating power $P_o$ / $E_n[0]$ & 40 W / 4.822632 J & Training windows $W_{\rm tr}$ / seeds & 6000 / 3\\
Reserve $E_n^{\min}$ / $R_{\rm ref}/N$ & 0 J / 18 Mbps & Radio exploration $\epsilon_{\min}^{\rm f}$ / $q_{\rm loc}$ & 0.05 / 0.8\\
Initial training spacing & 31 m & Long validation windows / frequency & 100 / 500 training windows\\
\bottomrule
\end{tabular*}
\end{table*}

\begin{figure*}[t]
\centering
\includegraphics[width=.98\textwidth]{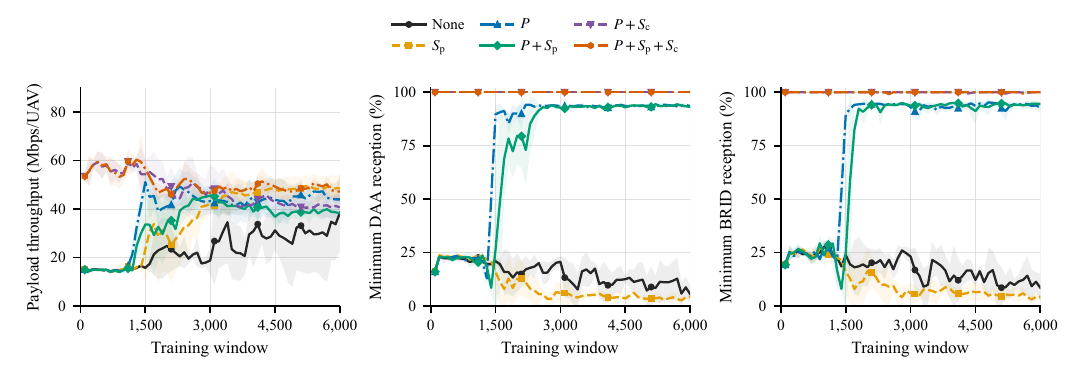}
\caption{Learning curves for the six core $H=20$ training configurations. Payload and minimum per-UAV DAA/BRID reception are pooled over nonoverlapping 100-window blocks within each training run. Lines and bands show the mean and sample standard deviation across three training seeds. Reception bands are clipped to the displayed range. $P$, $S_{\rm p}$, and $S_{\rm c}$ denote quadratic penalties and the physical and communication shields used during training; None denotes MADQN without these components.}
\label{fig:tmc-learning-training}
\end{figure*}

\begin{figure*}[t]
\centering
\includegraphics[width=.98\textwidth]{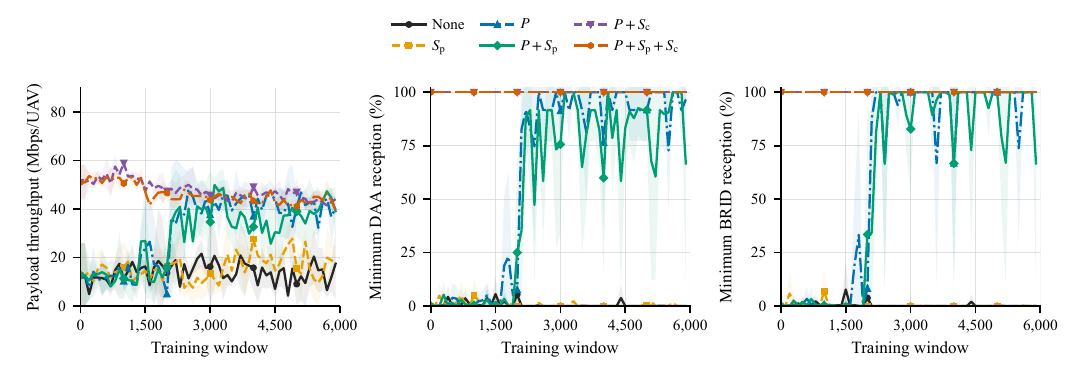}
\caption{Periodic greedy evaluation for the same configurations. Each evaluation point covers ten continuous windows; reception is averaged within each UAV before taking the minimum. Lines and bands show means and sample standard deviations across training seeds. Reception bands are clipped to the displayed range.}
\label{fig:tmc-learning}
\end{figure*}

\subsection{Simulation Settings}
Table~\ref{tab:tmc-simulation} lists the network and learning parameters.
The UAV training layout in $\mu_0$ is a regular pentagon with
31 m sides, initialized once per run. Evaluation
starts from distinct points of $\{-50,0,50\}^2$, at least 50 m apart.
The horizontal region is $\mathcal Q_{\rm h}=[-100,100]^2$ in metres,
and the gNB is at its center. The gNB and ground-receiver heights
are 10 and 1.5 m, respectively. Ground-receiver speeds are drawn
uniformly from $[0.8,1.3]$ m/s. Each initial horizontal coordinate is
drawn independently and uniformly from $\{-50,\ldots,49\}$ m.
Initial headings cycle through up, down, right, and left in receiver
index order. Each UAV has one assigned BRID receiver. The broadcast
target is $\eta_{\min}=1$, and Table~\ref{tab:tmc-simulation} specifies
the zero energy reserve and reward normalization.

UAV and ground receivers use 3 dBi antenna gains and 9 dB noise
figures. The gNB uses 8 dBi and 5 dB, respectively. Reference noise
is $-114$ dBm per subchannel, the Rician factor is $K=10^{15/10}$,
and self-coupling loss is 50 dB. The geometry keeps broadcast links
below their path-loss breakpoints. The distance offset is
$\varepsilon_d=10^{-3}$ m, and $d_0=3$ m. The path-loss coefficient
triples are $(28,22,20)$ for UAV--gNB, $(41,22.7,20)$ for LoS,
and $(22.7,36.7,26)$ for NLoS. We use $q_{\rm L}=0.95$ for DAA
and $(a_{\rm L},b_{\rm L})=(9.61,0.16)$ for the urban BRID model.
Shadowing standard deviations are 8 dB for UAV--gNB and 3 dB for
DAA, BRID, and the initial self-coupling draw. Decorrelation distances
are 10 m for DAA and 50 m for UAV--gNB and BRID.
Radio inputs comprise 275 shared CSI
features and ten relative-position entries; mobility uses the same
ten geometry entries defined in \eqref{eq:local-geometry}.
The communication shield in the five-UAV, five-subchannel simulator
uses nine power pairs and 120 channel assignments.

Eight MADQN training configurations combine quadratic feedback ($P$),
physical ($S_{\rm p}$), and communication ($S_{\rm c}$) shielding.
Seven use $H=20$;
$P+S_{\rm p}+S_{\rm c}$ additionally uses $H=1$. Each configuration
is trained for 6000 windows with three independent seeds (1234, 2345,
3456), totaling 24 runs. Initial weights and node positions match
across configurations within each seed. The base exploration
probability $\epsilon$ stays at one for the first 501 windows and
then decreases by 0.001 before each subsequent window until it reaches
zero. Mobility follows this schedule. Radio exploration uses
the floor and local share in Table~\ref{tab:tmc-simulation}. With $q_{\rm rec}=0.8$, mobility
replay draws 80\% of samples from the latest $C_{\rm rec}$
completed intervals and 20\% from the full archive. We set
$C_{\rm rec}=\lfloor 500T/H\rfloor$, the interval count in 500 full
windows for the evaluated values of $H$. Broadcast coefficients use
$W_{\rm B,0}=500$, $W_{\rm B}=100$, and $\kappa_B=2$ in
\eqref{eq:broadcast-penalty-update}, while battery and separation
coefficients use $\kappa=1.1$. UAV and ground-receiver
positions, ground-receiver headings, and shadow states persist across training windows.
Each window resets batteries to $E_n[0]$ and timing to $t=0$,
and draws new LoS random variables.

To avoid treating floating-point deviations at a distance boundary
as violations, the simulator applies a 0.01 m tolerance
(with a $10^{-12}$ m roundoff guard). Physical checks and violation
counts use $d_{\rm chk}=d_{\min}-\tau_d$, where
$\tau_d=(0.01+10^{-12})$ m. The resulting threshold is approximately
29.99 m. For training, a 2 m buffer provides feedback as UAVs
approach the separation limit, before a physical violation occurs.
In \eqref{eq:training-residual}, $\phi_D(d)=(32\,{\rm m}-d)/d_{\min}$
when $d<32\,{\rm m}-\tau_d$ (approximately 31.99 m), and is zero
otherwise.

Periodic greedy evaluation uses ten continuous windows with seed
920000 after training windows $1,101,\ldots,5901$. Every 500 training
windows, a longer evaluation uses 100 continuous windows with seed
925000. Both use fixed network parameters and random streams
independent of training.

Final tests use the networks obtained at the end of training. Each
protocol comprises 100 windows of 100 slots. Continuous tests (C) carry UAV/receiver positions and
shadowing history into the next episode, while resetting batteries,
the slot clock, and the window's LoS random variables. Channel updates
within each window follow Section~\ref{sec:model}.
Independent-reset tests (I) recreate the environment each episode,
redrawing UAV positions from the same safe grid, resampling ground-receiver
positions and channels, and resetting batteries and timing.
C reveals accumulated spatial effects; I assesses independently
initialized deployments. The continuous seed is 930000, and
independent window $w$ uses seed $940000+w$, shared across
configurations. Training and evaluation use the same SIC receiver,
channel models, and shield settings for each configuration.

Undiscounted test throughput averages the aggregate payload rate
$R^{(w)}[t]$ (bits/s) over $N_{\rm ev}$ windows, nominal slots, and UAVs:
\begin{equation}
\overline R_{\rm test}
=\frac{10^{-6}}{N N_{\rm ev}T}
\sum_{w=1}^{N_{\rm ev}}\sum_{t=0}^{T-1}R^{(w)}[t].
\label{eq:tmc-test-throughput}
\end{equation}
This metric uses the same instantaneous payload quantity as the
learning reward, with equal temporal weights, and is reported in
Mbps/UAV. Minimum reception is the lowest per-UAV average over windows
within a run; DAA additionally averages its four peer links.
For MADQN and QP-MAPPO, means and sample standard deviations aggregate
these run-level metrics across training seeds. In communication-protected tests,
proposed reception is measured before repair on the resulting
protected trajectories.

Endpoint and swept counts, $V_{\rm end}$ and $V_{\rm swept}$,
tally unordered pair-slots with endpoint or swept distances below
$d_{\rm chk}$, respectively. Rates divide by $N_{\rm ev}T\binom N2$.
Endpoint counts apply the stated tolerance to \eqref{eq:p1-distance}.
Swept counts also capture separation losses along connecting segments.

\subsection{Benchmark Definitions}
\label{subsec:tmc-benchmark-definitions}
QP-MAPPO follows the multi-agent actor--critic framework
\cite{NEURIPS2022_9c1535a0}. Each UAV has radio and mobility actors
with corresponding critics using the same inputs as MADQN. The radio
actor factorizes its policy into four categorical heads of sizes
$3,B,3,B$, selecting broadcast power, broadcast subchannel, payload
power, and payload subchannel. Their joint action set matches that
of the 225-output radio Q-network. The mobility
actor selects one of five actions every 20 slots.

The cost terms, initial coefficients, and $10^5$ coefficient cap
match MADQN. QP-MAPPO uses the same staged broadcast update in
\eqref{eq:broadcast-penalty-update}. After each on-policy rollout
update, a battery or separation coefficient $\rho$ increases to
$\min\{10^5,1.5\rho+0.05\}$ if its mean deficit over the rollout
exceeds 0.02. Otherwise it remains unchanged. The mobility branch
accumulates discounted rewards and slotwise quadratic costs over
each decision interval. Value and advantage recursion use the
interval discount, and the advantage trace advances once per
mobility decision. Both branches mask continuation at window ends
and energy stops.

Each update uses five on-policy windows and four optimization epochs.
Adam uses a learning rate of $3\times10^{-4}$, with $\gamma=0.95$
and generalized advantage estimation parameter $\lambda=0.95$ per
radio slot or mobility decision. The radio minibatch size is 128,
and the mobility branch uses its full rollout batch. The PPO ratio
clip is 0.2, the entropy and value-loss weights are 0.01 and 0.5,
and gradient norms are clipped at 0.5 per actor and critic.
Both shields are disabled in training and evaluation. The system
model, initial training layout, separation buffer, validation schedules,
and 6000-window budget with three seeds match the corresponding
unshielded MADQN experiment. Training samples the categorical
policies, and evaluation selects their most probable actions.

\begin{table*}[!t]
\centering
\begin{threeparttable}
\caption{Final greedy-test performance (mean $\pm$ sample standard deviation across three training seeds)}
\label{tab:tmc-final}
\footnotesize
\setlength{\tabcolsep}{3pt}
\renewcommand{\arraystretch}{1.08}
\begin{tabular*}{\textwidth}{@{\extracolsep{\fill}}cccccrrrrr@{}}
\toprule
$P$ & $S_{\rm p}$ & $S_{\rm c}$ & $H$ & Test
& \shortstack{Payload rate $\uparrow$\\(Mbps/UAV)}
& \shortstack{Minimum DAA $\uparrow$\\(\%)} & \shortstack{Minimum BRID $\uparrow$\\(\%)}
& \shortstack{Endpoint\\$V_{\rm end}\downarrow$}
& \shortstack{Swept\\$V_{\rm swept}\downarrow$}\\
\midrule
0 & 0 & 0 & 20 & C & $12.53\pm5.35$ & $6.64\pm10.31$ & $0.04\pm0.05$ & $8933\pm3478$ & $8935\pm3478$\\
0 & 0 & 0 & 20 & I & $13.16\pm1.00$ & $11.01\pm4.35$ & $13.53\pm5.76$ & $0$ & $0$\\
\addlinespace[2pt]
0 & 1 & 0 & 20 & C & $16.44\pm6.62$ & $0.99\pm1.72$ & $0.07\pm0.13$ & $0$ & $0$\\
0 & 1 & 0 & 20 & I & $13.94\pm1.40$ & $9.60\pm10.24$ & $10.27\pm10.68$ & $0$ & $0$\\
\addlinespace[2pt]
1 & 0 & 0 & 20 & C & $39.77\pm10.86$ & $\mathbf{91.48}\pm14.76$ & $\mathbf{100.00}$ & $4993\pm4607$ & $4994\pm4608$\\
1 & 0 & 0 & 20 & I & $41.86\pm8.97$ & $\mathbf{90.24}\pm13.32$ & $\mathbf{100.00}$ & $0$ & $0$\\
\addlinespace[2pt]
1 & 1 & 0 & 20 & C & $30.98\pm16.53$ & $90.32\pm16.72$ & $96.12\pm6.54$ & $0$ & $0$\\
1 & 1 & 0 & 20 & I & $31.03\pm16.67$ & $87.18\pm15.74$ & $94.72\pm4.85$ & $0$ & $0$\\
\addlinespace[2pt]
1 & 0 & 1 & 20 & C & $44.40\pm6.32$ & $100.00$ & $100.00$ & $5193\pm3081$ & $5194\pm3082$\\
1 & 0 & 1 & 20 & I & $47.07\pm5.31$ & $100.00$ & $100.00$ & $0$ & $0$\\
\addlinespace[2pt]
0 & 1 & 1 & 20 & C & $46.92\pm2.87$ & $100.00$ & $100.00$ & $0$ & $0$\\
0 & 1 & 1 & 20 & I & $51.80\pm1.58$ & $100.00$ & $100.00$ & $0$ & $0$\\
\addlinespace[2pt]
1 & 1 & 1 & 20 & C & $44.59\pm1.86$ & $\mathbf{100.00}$ & $\mathbf{100.00}$ & $\mathbf{0}$ & $\mathbf{0}$\\
1 & 1 & 1 & 20 & I & $45.71\pm2.32$ & $\mathbf{100.00}$ & $\mathbf{100.00}$ & $\mathbf{0}$ & $\mathbf{0}$\\
\addlinespace[2pt]
1 & 1 & 1 & 1 & C & $44.44\pm0.95$ & $100.00$ & $100.00$ & $0$ & $0$\\
1 & 1 & 1 & 1 & I & $46.57\pm2.27$ & $100.00$ & $100.00$ & $0$ & $0$\\
\bottomrule
\end{tabular*}
\medskip
\textit{Pre-repair reception and communication-shield intervention ($H=20$)}\par\smallskip
\begin{tabular*}{\textwidth}{@{\extracolsep{\fill}}ccrrrr@{}}
\toprule
$P$ & Test & \shortstack{Mean proposed DAA $\uparrow$\\(\%)}
& \shortstack{Mean proposed BRID $\uparrow$\\(\%)}
& \shortstack{UAV decision\\modification $\downarrow$\\(\%)}
& \shortstack{Communication shield\\intervention $\downarrow$\\(\% of slots)}\\
\midrule
0 & C & $25.00\pm13.63$ & $25.27\pm8.64$ & $87.20\pm15.09$ & $100.00$\\
0 & I & $23.19\pm8.09$ & $27.93\pm9.76$ & $93.78\pm5.87$ & $100.00$\\
1 & C & $\mathbf{100.00}$ & $\mathbf{100.00}$ & $\mathbf{0.00}$ & $\mathbf{0.00}$\\
1 & I & $\mathbf{99.61}\pm0.68$ & $\mathbf{99.94}\pm0.11$ & $\mathbf{1.30}\pm2.26$ & $\mathbf{6.18}\pm10.70$\\
\bottomrule
\end{tabular*}
\begin{tablenotes}[flushleft]
\footnotesize
\item[] Bold means highlight unshielded reception with penalties and the protected execution and repair outcomes with penalties and both shields at $H=20$. Every configuration uses MADQN with the same shield settings during training and testing. C carries geometry between episodes; I reinitializes each episode. Each run covers 100 windows and 10,000 joint slots per protocol. Minimum DAA and BRID are the lowest time-averaged reception rates among UAVs in each run. $V_{\rm end}$ and $V_{\rm swept}$ count unordered pair-slots below the tolerance-adjusted threshold $d_{\rm chk}$ at endpoints and along connecting segments. The lower panel covers the four $H=20$ dual-shield entries and averages pre-repair reception over UAVs. UAV modification counts a decision once if any radio component changes, using 50,000 UAV-slots per run; shield intervention counts slots in which at least one UAV changes a radio component, using 10,000 joint slots per run. Energy violations and unserved slots are zero in every run.
\end{tablenotes}
\end{threeparttable}
\end{table*}

\begin{figure*}[!t]
\centering
\includegraphics[width=.98\textwidth]{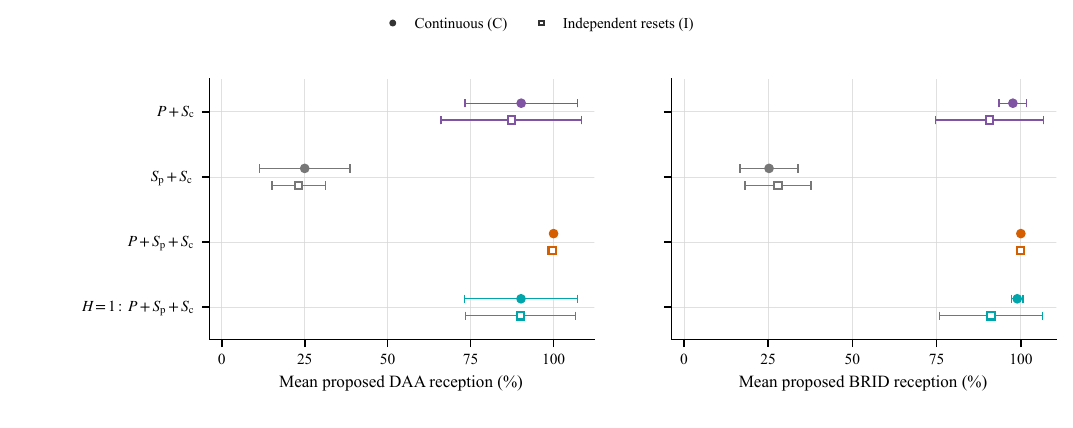}
\caption{Mean DAA and BRID reception before communication repair on the resulting shielded trajectories. Markers and error bars represent training-seed means and sample standard deviations. All plotted configurations achieve 100\% executed reception.}
\label{fig:tmc-feedback}
\end{figure*}

\begin{table*}[t]
\centering
\begin{threeparttable}
\caption{QP-MAPPO, centralized feasible reference, and throughput upper bounds}
\label{tab:tmc-benchmarks}
\footnotesize
\setlength{\tabcolsep}{5pt}
\renewcommand{\arraystretch}{1.08}
\begin{tabular*}{\textwidth}{@{\extracolsep{\fill}}lcrrrr@{}}
\toprule
Reference & Test & \shortstack{Payload rate $\uparrow$\\(Mbps/UAV)}
& \shortstack{Minimum DAA $\uparrow$\\(\%)} & \shortstack{Minimum BRID $\uparrow$\\(\%)}
& \shortstack{Unsafe pair-slots\\$V_{\rm swept}\downarrow$}\\
\midrule
QP-MAPPO & C & $18.65\pm2.58$ & $9.78\pm16.93$ & $24.57\pm42.56$ & $5255\pm3935$\\
QP-MAPPO & I & $18.45\pm0.83$ & $16.33\pm28.29$ & $26.65\pm46.16$ & $0$\\
\addlinespace[2pt]
Centralized feasible reference $L$ & C & 62.074 & 100.00 & 100.00 & 0\\
Centralized feasible reference $L$ & I & 65.202 & 100.00 & 100.00 & 0\\
\addlinespace[2pt]
Conditional radio Upper Bound $U$ & C & 62.074 & -- & -- & --\\
Conditional radio Upper Bound $U$ & I & 65.202 & -- & -- & --\\
\addlinespace[2pt]
Interference-free envelope $U_{\rm rel}$ & C & 73.003 & -- & -- & --\\
Interference-free envelope $U_{\rm rel}$ & I & 76.126 & -- & -- & --\\
\bottomrule
\end{tabular*}
\begin{tablenotes}[flushleft]
\footnotesize
\item[] C: continuous; I: independent resets. Each evaluation uses $H=20$ and 100 windows of 100 slots per protocol. QP-MAPPO entries are means and sample standard deviations across three training seeds, evaluated with fixed policy parameters and neither shield. Other entries are protocol means. $L$ is an executed feasible allocation; $U$ and $U_{\rm rel}$ are upper values without associated executed reception or separation metrics. All executed references have zero energy violations and unserved slots.
\end{tablenotes}
\end{threeparttable}
\end{table*}

The centralized feasible reference $L$ holds UAV positions fixed and
searches 120 orthogonal channel assignments using network CSI.
Each UAV's two streams share its assigned channel, with legal powers
selected jointly from the nine power pairs to maximize payload
throughput within this family while delivering every required
broadcast. Broadcast decoding retains payload interference, and
payload scoring applies the gNB decoding condition in
\eqref{eq:tmc-sic-interference}. Executed allocations
are checked for energy and separation.

The conditional radio upper bound $U$ applies at each realized
channel state along the fixed-position reference trajectory. With
all-to-all DAA and an SINR threshold of 3, two co-channel broadcasts
cannot both pass at a third UAV: their SINRs there have product
less than one. Thus the five broadcasts must occupy distinct
subchannels. For each such assignment, $U$ allows payloads to use
any band subject to necessary reception conditions. It retains
unavoidable foreign broadcast interference and relaxes remaining
interference, permitting own-stream SIC under a relaxed decoding
test. The interference-free envelope $U_{\rm rel}$ uses maximum
legal payload power and the best subchannel at the same realized
states. Both are averaged using the test-throughput metric and
bound radio allocation on those states. Moving policies induce
different channel states.

\subsection{Learning Throughput and Broadcast Service}
\label{subsec:tmc-learning-results}
Quadratic feedback improves learned broadcast service without
communication repair (Figs.~\ref{fig:tmc-learning-training}
and~\ref{fig:tmc-learning}). In continuous final tests without either
shield, adding $P$ raises minimum DAA and BRID reception from
6.64\% and 0.04\% to 91.48\% and 100\%, respectively. Payload
throughput increases from 12.53 to 39.77 Mbps/UAV. Independent resets
show the same direction of change, with 90.24\% minimum DAA,
100\% minimum BRID, and 41.86 Mbps/UAV under $P$.
With the physical shield retained, adding $P$ also improves both
reception metrics and payload throughput in both protocols
(Table~\ref{tab:tmc-final}).

\subsection{Communication Repair and Processing Cost}
\label{subsec:tmc-repair-results}
Every communication-protected configuration delivers all required
broadcasts in both final-test protocols (Table~\ref{tab:tmc-final}).
At $H=20$ with both shields, adding quadratic feedback raises mean
pre-repair DAA and BRID reception to 100\% in continuous tests and
to 99.61\% and 99.94\% under independent resets
(Fig.~\ref{fig:tmc-feedback}). In these tests, every joint search
changes at least one radio action, so search and intervention counts
coincide. The intervention rate falls from 100\% in both protocols
to 0\% and 6.18\%, respectively. The fraction of UAV radio decisions modified by repair
falls from 87.20\% and 93.78\% to 0\% and 1.30\%, respectively.

With both shields enabled at $H=20$, adding quadratic feedback preserves full broadcast delivery and reduces the frequency of joint radio search. Mean payload throughput is lower in both test protocols (Table~\ref{tab:tmc-final}).
A proposal that passes the reception checks can proceed directly to transmission, skipping the joint assignment and power selection in Section~\ref{subsec:joint-protection}.

\begin{table}[!t]
\centering
\caption{Communication-shield wall-clock time in final tests with both shields and $H=20$}
\label{tab:tmc-shield-runtime}
\begin{threeparttable}
\footnotesize
\setlength{\tabcolsep}{4pt}
\begin{tabular}{@{}ccrrrr@{}}
\toprule
$P$ & Test & Search (\%) & Mean (ms) & Median (ms) & P95 (ms)\\
\midrule
0 & C & 100.00 & 1.950 & 1.853 & 2.719\\
1 & C & 0.00   & 0.743 & 0.699 & 1.139\\
0 & I & 100.00 & 1.809 & 1.721 & 2.207\\
1 & I & 6.18   & 0.837 & 0.707 & 1.938\\
\bottomrule
\end{tabular}
\begin{tablenotes}[flushleft]
\footnotesize
\item[] C: continuous. I: independent resets. Each row pools 30,000
joint slots across three training seeds. P95 denotes the 95th percentile.
\end{tablenotes}
\end{threeparttable}
\end{table}

For both dual-shield configurations, Table~\ref{tab:tmc-shield-runtime}
reports wall-clock time recorded during the final tests by Python's time counter. 
The shield runs on the Apple M3 Pro CPU
with Python 3.12 and NumPy 1.26.4. Timing starts from the prepared channel state and covers gain
calculation, proposal checks, and any joint repair. With quadratic feedback,
the mean shield time falls by 62\% in continuous tests and by 54\%
under independent resets. Within the penalized independent-reset tests,
the mean is 0.737 ms on slots that pass the initial check and 2.356 ms
on slots that require search.

\subsection{Comparison with Benchmarks}
\label{subsec:tmc-benchmark-results}
With both shields disabled, DT-QP-MADQN attains 39.77 and
41.86 Mbps/UAV in continuous and independent-reset tests, compared
with 18.65 and 18.45 Mbps/UAV for QP-MAPPO
(Table~\ref{tab:tmc-benchmarks}).
Minimum BRID reception is 100\% in both protocols for DT-QP-MADQN
and 24.57\% and 26.65\% for QP-MAPPO. Minimum DAA reception also
favors DT-QP-MADQN in both protocols. Both unshielded learners incur
continuous-test separation violations, averaging 4994 swept pair-slots
for DT-QP-MADQN and 5255 for QP-MAPPO.

The fixed-position feasible reference delivers all required broadcasts
and achieves 62.074 and 65.202 Mbps/UAV in continuous and
independent-reset tests. Its throughput agrees to three decimal places
with the conditional radio upper bound in both protocols, indicating
tight bounds on the reference's realized channel states. The reference
searches for a radio allocation in every slot at fixed geometry.
DT-QP-MADQN also selects mobility actions. With the communication
shield enabled, proposals that meet all reception targets bypass
joint radio search.

\begin{figure}[t]
\centering
\includegraphics[width=\columnwidth]{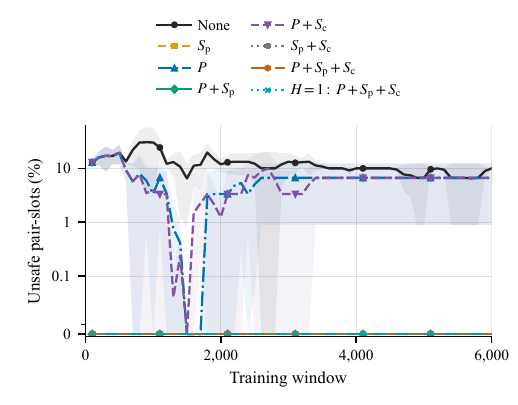}
\caption{Executed swept-separation violation rates during training for all eight configurations. Rates use unordered pair-slots; lines and bands show means and sample standard deviations across three training seeds. The vertical scale is logarithmic above 0.03\% and linear near zero.}
\label{fig:tmc-safety-learning}
\end{figure}

\subsection{Decision Intervals}
\label{subsec:tmc-cadence-results}
The $H=1$ control uses both shields and the same Q-network architectures
and nominal UAV speed as $H=20$. Its displacement per mobility decision
is 0.01 m, compared with 0.2 m at $H=20$. Each window contains 100 radio
decisions and either 100 or five mobility decisions. Both schedules
allow at most 1 m of travel per UAV per window; $H=20$ reduces mobility
inference calls by 95\%, as counted in \eqref{eq:inference-cost}.
For the networks in Table~\ref{tab:tmc-simulation}, one radio and one
mobility evaluation require 81,664 and 18,304 dense-layer
multiply--accumulates, respectively. With $T=100$, using $H=20$
reduces their combined count by 17.4\% relative to $H=1$.
Both schedules achieve full broadcast delivery and zero observed
separation violations with both shields. The $H=1$ policies require
communication repair in 33.65\% and 39.35\% of continuous and
independent-reset slots on average.

\subsection{Inter-UAV Separation}
\label{subsec:tmc-physical-results}
Mean training swept-separation violation rates are 12.42\% for
unconstrained MADQN, 6.51\% for $P$, and 6.29\% for $P+S_{\rm c}$.
The physically protected configurations record zero violations during
training (Fig.~\ref{fig:tmc-safety-learning}).

All physically protected configurations record zero endpoint and
swept violations in both final-test protocols
(Table~\ref{tab:tmc-final}). Without physical shielding, continuous
tests average 8935 swept unsafe pair-slots for unconstrained MADQN,
4994 for $P$, and 5194 for $P+S_{\rm c}$. These results distinguish
the reduction obtained with learned separation feedback from the
execution protection provided by the physical shield.

For $H\in\{1,20\}$, independent resets provide a geometric margin:
UAVs start at least 50 m apart and each travels at most $v_{\rm UAV}T\Delta t=1$ m
per window, giving
\begin{equation}
d_{nm}[t]\ge50-1-1=48\ {\rm m}>d_{\min}=30\ {\rm m}.
\label{eq:tmc-independent-distance-bound}
\end{equation}
The bound also holds along the connecting segments, consistent with
zero independent-test violations under this reset margin.
Continuous tests permit cumulative movement across windows and
reveal the separation gains from physical protection beyond this
reset margin.

\section{Conclusion}
\label{conclusions}
We developed DT-QP-MADQN to coordinate payload transmission, safety
broadcasting, and mobility in shared-spectrum UAV swarms. Two-timescale
control preserved slotwise radio adaptation with fewer mobility
evaluations. Quadratic penalties retained feedback on violations in the
original proposals, while shields checked those proposals at execution.
In continuous tests with both shields and the slower mobility cadence,
adding these penalties reduced mean communication-shield processing
time by 62\% while maintaining delivery of 100\% of required safety
broadcasts. More reliable proposals
thus reduced the need for online repair, while the shields preserved
protection when the learned policies needed correction.

\bibliographystyle{bibtex/TMC/IEEEtran}
\bibliography{bibtex/TMC/IEEEabrv,bibtex/TMC/reference}
\end{document}